# Conceptualizing the Conditions for Generative AI to Learn Implicit Knowledge — Using the Example of Vibe Coding and Debugging

Wolfgang Eppler[1], Clemens Ackerl[1], Reinhard Heil[1]

[1]Institute for Technology Assessment and Systems Analysis (ITAS), Karlsruhe Institute of Technology (KIT)

**Abstract.** In current debates on skill shortages, generative AI (genAI) is frequently positioned as a substitute for skilled labour. This view rests on the assumption that genAI can acquire not only explicit, codified knowledge of human workers but also the implicit knowledge embedded in their everyday work practices. However, from a practice-oriented Science and Technology Studies and Technology Assessment perspective, this assumption is problematic. Implicit knowledge is not stored as a transferable resource. It is generated through situated interactions with objects and feedback from the material and social world.

This paper examines the conditions under which genAI can process implicit knowledge, using vibe coding and debugging (VC&D) as a case study. VC&D is often presented as a paradigmatic application of genAI and is expected to replace programmers or fundamentally shift the focus of their work. If this expectation holds, it provides a benchmark for assessing substitution claims in other occupations. Conversely, difficulties in replacing programmers suggest even greater challenges for the application of genAI in less formalized forms of work.

Drawing on Nonaka and Takeuchi’s SECI model of knowledge dimensions and Brandom’s analytical pragmatism, this paper outlines five conditions for the successful explication and transfer of implicit knowledge. It argues that strong claims about labour substitution rest on a reductive understanding of knowledge and knowledge transfer. The analysis refutes far-reaching automation narratives and highlights the need for a more differentiated division of labour between humans and machines — one that is only beginning to take shape.

## 1 Introduction

Generative AI (genAI) is discussed as both an opportunity and a risk in the context of labour shortages[1]. Organizations associate its deployment with the expectation of supporting human labour, increasing productivity, or partially or fully substituting certain tasks and positions. In contrast, critical perspectives point to potential job losses, deskilling processes, and work intensification. The extent to which genAI is actually capable of replacing human labour depends, among other factors, on the forms of knowledge underlying the respective activities[2].

[1] https://www.oecd.org/en/publications/ai-and-skills_f843b352-en/full-report.html, June 5, 2026

This paper argues that the substitution of human labour by genAI remains limited, primarily due to the challenge of handling of implicit knowledge, i.e. knowledge embedded in routinized and situated practices. While explicit knowledge can be articulated linguistically and stored in documents, manuals, or databases, implicit knowledge emerges through practical engagement with specific situations, material environments, and social contexts (Suchman, 2007). Such knowledge cannot easily be articulated or transferred and therefore falls outside the forms of knowledge on which current genAI systems primarily rely.

The relevance of this problem with implicit knowledge can be illustrated through *vibe coding*, particularly debugging (VC&D). In this context, developers provide an LLM[3] with a prompt describing a task, and the LLM then generates the source code automatically. Such applications are often treated as paradigmatic cases of agentic AI and precursors of a broader transformation of knowledge-intensive work. They are analytically important because they frequently serve as reference cases for wider claims about labour substitution. If fundamental limitations in acquiring and applying implicit knowledge appear even in these relatively formalized domains, similar difficulties are likely to arise in less formalized fields of work.

Debugging requires not only technical expertise but also the ability to develop situation-specific and sometimes creative problem-solving strategies to ensure the software stability, functionality, and security[4]. Its complexity increases further when customer requirements change during development or new components are integrated into established, often poorly documented legacy systems. Such systems frequently consist of historically evolved and only partially transparent dependencies whose interactions are difficult to predict.

---

[2] In the debate over whether certain human activities can be replaced by AI, it is difficult to avoid comparing the characteristics attributed to humans and those attributed to AI. Such a comparison creates polarization on both a factual and a linguistic level. On the one hand, characteristics attributed to humans are hastily ascribed to AI because of its linguistic capabilities (anthropomorphism); on the other hand, they are hastily denied to AI because of its lack of integration into our physical and social environment (anthropocentrism). Intentional speech acts or the description of mental states are particularly susceptible to such polarization. Clarifying terms helps to avoid this polarization. One example is “saying,” which, in humans, is a speech act — and thus an action — to which meaning is attributed by the conversation partners. In the case of AI, “saying” is not an action — due to the lack of actuators — but merely linguistic output. Whether this carries meaning is a matter of debate. Bender and Koller (2020) argue against this from an anthropocentric perspective. Following Brandom (1994, 2008), however, we assume that the meaning of a linguistic expression depends solely on how it is used by the linguistic community.

[3] LLM (Large Language Model) and genAI (generative AI) are used interchangeably here, although LLM refers more specifically to the Transformer architecture, while genAI refers to the ability of current AI systems to generate text, code, images, and video.

A considerable share of the competencies required for debugging is based on implicit knowledge acquired through practical engagement with specific systems and problem situations. This knowledge can only be formalized and transferred to a limited extent. While certain procedures can be conveyed during the onboarding of new employees, a substantial portion of experiential knowledge remains tied to individual practice and situated problem-solving capacities.

Regarding implicit knowledge, two distinct expectations currently shape discussions about genAI. First, genAI is expected to support processes of knowledge articulation and organizational knowledge transfer. The aim is to document employees’ implicit experiential knowledge as comprehensively as possible and make it accessible to others. Particularly in the context of labour shortages and the retirement of experienced employees, genAI is increasingly used to support interviews, documentation processes, and the creation of manuals, thereby facilitating the externalization of knowledge more efficiently (Rank et al., 2025).

Second, more far-reaching expectations extend beyond merely supporting knowledge articulation. In this view, genAI should not only assist in documenting implicit knowledge but should be capable of acquiring and applying such knowledge itself in the form of agentic systems (Khalili & Jahanbakht, 2025). The focus thus shifts from transferring knowledge to new employees toward the possibility of replacing human workers with so-called agentic AI systems capable of autonomously performing tasks based on learned routines and practices[5].

---

[4] Particularly persistent are so-called *“Heisenbugs”*, software defects that disappear or alter their behaviour when they are observed or investigated. This phenomenon is often caused by *race conditions* — errors that depend on the precise timing and ordering of concurrent operations — which may be unintentionally modified simply by activating a debugger.

[5] Until recently, only humans with their intentions were considered agents — with some uncertainty as to whether other primates might also be capable of intentional action (but unable to express their intentions linguistically). Now, AI agents have been joined as potential agents, and they are increasingly capable of replacing human activities. The status of AI agents as agents differs from that of humans. Depending on one’s worldview, the differences are seen in the lack of normativity in AI agents (and thus the lack of responsibility) (Brandom, 1994), the lack of intentionality (Bender and Koller, 2020), or the fact that they are machines made by humans (Anders, 1956) rather than naturally born humans. In all these cases, the actions of AI agents can be viewed as if they had goals, beliefs, or preferences (Vaihinger, 1911). It is in this sense that “action” is used in the following.

To analyse these expectations, the following chapters draw on two theoretical approaches that centre on the distinction between implicit and explicit knowledge. The first is Nonaka and Takeuchi’s SECI model (1995), which is influential in knowledge and organizational management and describes transformations between different forms of knowledge. The second, Brandom’s analytical pragmatism (1994, 2008) understands knowledge as emerging through practical activity and its feedback relations with the environment.

From the perspective of practice-oriented Science and Technology Studies (STS) and Technology Assessment (TA), this distinction is particularly relevant because contemporary debates often suggest that explicit knowledge is processed by symbolic AI, whereas implicit knowledge is handled by data-driven machine learning approaches. However, this dichotomy is overly simplistic. Although modern genAI systems rely on methods that are not explicitly rule-based, they are trained predominantly on large textual corpora. These training datasets, which may contain more than a trillion tokens, primarily consist of linguistically articulated and therefore already externalized knowledge. Implicit knowledge, by contrast, is embedded in practices, material arrangements, and social interactions. It emerges within concrete contexts of action and frequently resists complete linguistic description.

While the increasing multimodality of contemporary genAI models expands the available data sources to include images, audio, and video, it does not fundamentally resolve this problem. From a practice-theoretical perspective, implicit knowledge is not simply an additional layer of information that could be captured through more data channels. Rather, it is embedded in practices and emerges through situated engagement with material and social environments (Reckwitz, 2002). Learning implicit practices therefore requires not only observation but participation in the relevant contexts of action. It is precisely at this point that a fundamental difference between human actors and contemporary genAI systems becomes apparent: while the latter possess extensive representations of practices, they remain only very limitedly embedded in the socio-material contexts in which implicit knowledge is produced and reproduced.

Whether genAI can ultimately substitute for human labour thus depends not only on its capacity to process information, but also on its ability to acquire and apply forms of implicit knowledge that emerge in situated practice. The debate surrounding VCD offers a particularly useful opportunity to investigate this issue, as software development is often portrayed as one of the occupational fields most susceptible to AI-driven automation. The following chapter examines these claims by analysing VC&D as a critical test case for the substitution of knowledge-intensive work.

# 2 Vibe Coding and Debugging as a Test Case

The current debate on VC&D is accompanied by far-reaching promises. genAI is expected to transform programming from a specialized technical activity into a process of articulating intentions. In this narrative, programming is no longer understood as the production of code but as the specification of desired outcomes in natural language. Slogans such as *“the hottest new programming language is English”* [6], *“if you can describe it, you can build it”*[7], and *“the dream: the interface between intent and output”*[8] express the idea that technical implementation can increasingly be delegated to genAI systems.

These expectations are reinforced by reports of the rapid diffusion of AI-assisted development tools. A growing proportion of software developers regularly use genAI systems for code generation, debugging, and documentation[9]. At the same time, concerns about potential job losses in software development are increasing. Media reports on layoffs in the technology sector are frequently linked to the introduction of new AI tools, although companies often cite additional factors such as macroeconomic conditions, market saturation, and increasing competitive pressures[10].

The central question is about assumptions of work and technological substitution that underpin the promises of the future. VC&D provides a particularly revealing case because software development is among the most highly formalized forms of knowledge work. Program code follows strict syntactic rules, can be automatically tested, and produces machine-readable error messages. Compared to many other occupations, the conditions for automation are therefore especially favourable. If limitations to substitution become visible even in this domain, they are likely to be even more pronounced in less formalized fields of work.

---

[6] Andrej Karpathy in https://x.com/karpathy/status/1886192184808149383, February 2, 2025

[7] Erik Brynjolfsson in https://www.facebook.com/MasterClassOfficial/videos/if-you-can-describe-it-you-can-build-it-erik-brynjolfsson-stanfords-leading-econ/26373978288929730/, April 2, 2026

[8] https://medium.com/the-what-if-series/what-if-vibe-coding-is-how-we-lose-control-of-agi-aa9b432afed3, June 7, 2025

[9] https://www.secondtalent.com/resources/vibe-coding-statistics/, May 12, 2026; https://survey.stackoverflow.co/2025/ai?utm_source=chatgpt.com, 2025

[10] We will not go into these and other business-related aspects in any further detail, as we are primarily interested in the practical differences that arise from the use of VC&D. Socio-economic consequences, insofar as they can be foreseen, are also the focus of our attention.

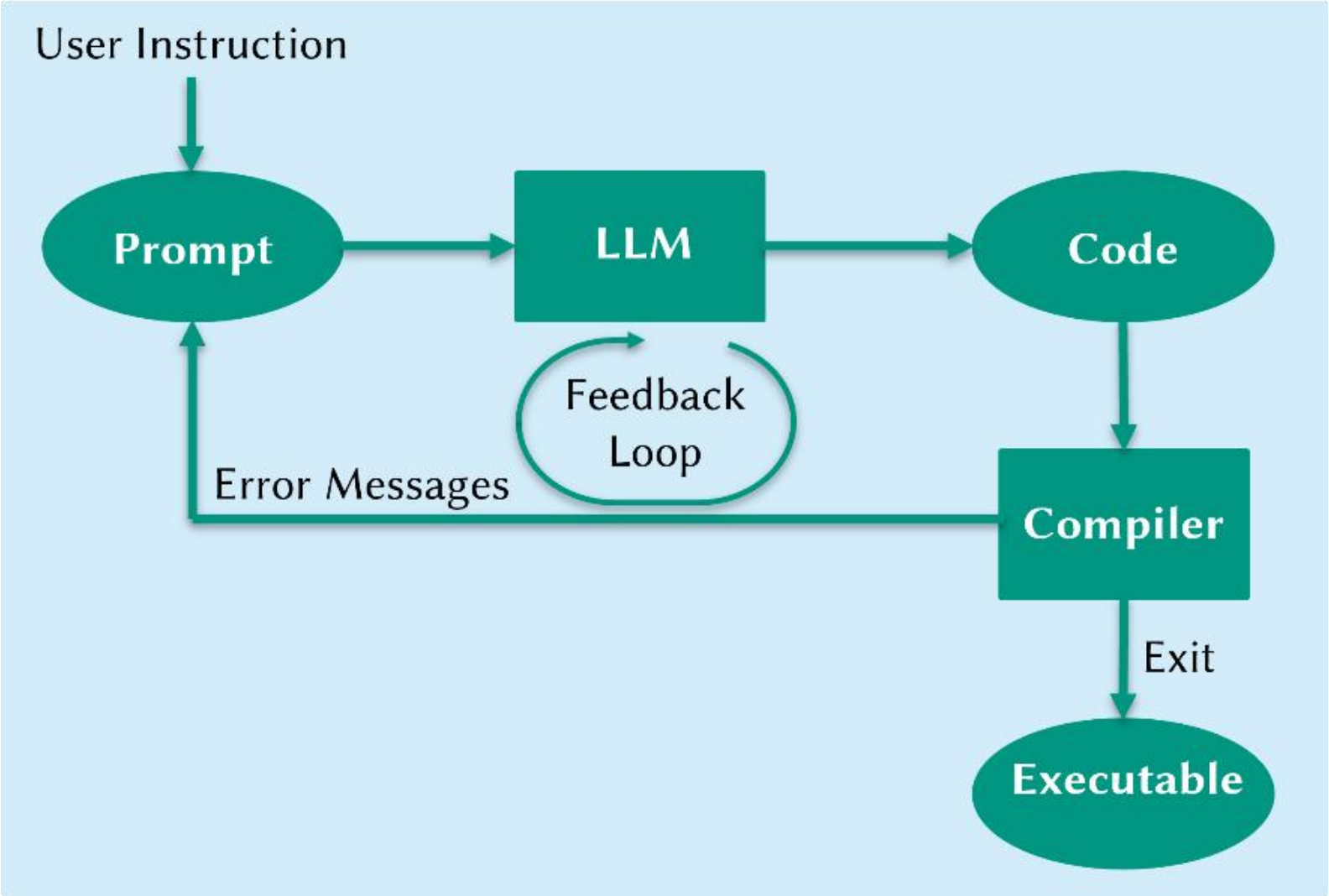

Fig. 1.: Feedback loop of a vibe coding and debug cycle. Figure by authors.

Empirical studies initially appear to support the high expectations associated with AI-assisted programming. Li and Krishnamachari (2026), for example, evaluate the performance of GPT-5 on a benchmark consisting of 56 programming tasks. Without additional support, the model achieves a success rate of only 39 percent. When documentation, manuals, and reference materials are provided, performance increases to approximately 60 percent. The most substantial improvement occurs when a compiler feedback loop is introduced (see Fig. 1). In this setup, compiler-generated error messages are fed directly back into the model, which iteratively revises its code. After multiple test cycles, the system achieves a success rate of 96 percent.

These findings are often interpreted as evidence that genAI systems are increasingly capable of replacing human programmers. A closer examination, however, suggests a different interpretation. The compiler functions as a highly standardized feedback mechanism that identifies errors unambiguously and translates them into machine-readable signals. The system does not need to understand why a particular solution is appropriate within a broader organizational or technical context; it merely needs to respond to clearly defined error signals. Experimental studies often reduce debugging to the correction of syntactic or functional errors. In professional software development, however, debugging encompasses much more. Errors arise not only from faulty code but also from incomplete requirements, conflicting customer expectations, organizational coordination problems, or the integration of new components into complex legacy systems. Identifying such problems requires more than technical expertise; it involves interpreting and mediating among technical, organizational, and social contexts.

Debugging is therefore not an isolated technical skill but a situated practice (Suchman, 2007). Programmers develop solutions through ongoing interactions with source code, development tools, colleagues, customers, and the material infrastructures of software projects. Problems are not simply discovered; they often emerge as problems only through these interactions. Consequently, debugging is characterized by uncertainty, hypothesis formation, experimentation, and iterative adaptation. Even highly experienced developers rarely possess complete knowledge in such situations. Instead, they rely on practical heuristics, accumulated experience, and context-specific judgments. If genAI systems could replace human workers on a large scale, software development — and particularly debugging — would be among the first domains in which such a transformation should become visible. But the claim that programmers can be replaced by AI rests on a reductionist conception of explicit knowledge, disregarding implicit knowledge.

Consequently, the widespread narrative of programmer replacement should be understood as an empty promise in a specific analytical sense. It extrapolates from successes achieved in highly formalized and feedback-rich environments to broader claims about the substitution of human expertise. The central question is therefore not whether genAI will replace programmers, but how work, expertise, and responsibility will be redistributed within increasingly AI-mediated socio-technical systems.

The following chapter addresses the question of what conditions are necessary for implicit knowledge to be made explicit or transferred in technical systems. Drawing on Nonaka and Takeuchi’s (1995) SECI model and Brandom’s analytical pragmatism (1994, 2008), it examines the mechanisms through which practical knowledge is articulated and derives conditions under which genAI may — or may not — be able to substitute for human expertise.

# 3 Implicit and Explicit Knowledge

The promise that genAI can replace programmers depends on the assumption that the knowledge embedded in programming practices can be fully externalized or directly learned by machines. This section argues that both assumptions are problematic. Knowledge is not a static object to be retrieved; it is embedded in socio-material practices involving people, tools, and organizations[11].

[11] The internal structure of an AI is essentially determined by the values of its billions of parameters. These are gradually established by a learning algorithm during the training phase. The parameters determine the observed response behavior of an AI. Does this structure contain “knowledge”? Knowledge is learned and is not visible from the outside. It can only be conceived subjectively or attributed to other actors (people, organizations, AI agents). In the following, “knowledge” is understood as the capacity required to produce a response. With this understanding, knowledge and organizational management have been able to extend the concept of knowledge to organizations. In this sense, it can

To analyze this expertise, the distinction between implicit and explicit knowledge is vital. Commonly associated with Michael Polanyi, this framework posits that “we can know more than we can tell” (Polanyi, 2009, p. 4). Implicit (or tacit[12]) knowledge is acquired through experience and participation in practices rather than through the explicit learning of rules. An experienced scientist organizing a workshop, for example, relies on numerous judgments, routines, and situational assessments that are rarely articulated but nevertheless guide successful action. Explicit knowledge, by contrast, can be formulated linguistically and expressed in propositions such as “all workshop papers will undergo peer review.”

Related discussions can be found in the work of Ryle (1949), who distinguished between *knowing how* and *knowing that*. Since then, a debate centers around whether implicit knowledge is merely unverbalized or inherently resistant to language. Subsequent work by Dreyfus and Dreyfus (2005), Stanley and Williamson (2001), and Löwenstein (2017) has further emphasized the situated character of expertise. Additionally, Janik (1988) and Baumard (1999) view tacit knowledge as an ongoing process enacted within socio-material arrangements. Consequently, the challenge of capturing knowledge is not merely one of representation, but of practice.

This is highly relevant to contemporary debates about labour shortages and aging workforces. Organizations face pressure to preserve expertise when experienced employees leave. In response, AI vendors market systems promising to capture implicit knowledge by transforming procedural know-how into explicit documentation[13]. Such claims assume organizational expertise can be systematically externalized for human or machine use.

The most influential framework for analyzing this process is the SECI model with its four modes of knowledge conversion *Socialization*, *Externalization*, *Combination*, *Internalization* developed by Nonaka and Takeuchi (1995). The process begins with *socialization*, in which implicit knowledge is transmitted through shared activities, observation, imitation, and practical participation. Apprentices learn from experienced

---

also be attributed to genAI. It is thus compatible with further distinctions, such as the differentiation between implicit and explicit knowledge.

[12] Instead of *implicit* or *tacit knowledge*, the terms *knowing how*, *procedural knowledge*, or *non-linguistic knowledge* are also commonly used. For the purposes of this paper, however, only the distinction between such forms of knowledge and *explicit knowledge* — that is, knowledge that can be articulated in language — is of relevance. Additional conceptual distinctions are therefore not pursued here. For an overview of the knowledge types discussed, see Gourlay (2002). As soon as an attempt is made to quantify or measure tacit knowledge, it is transformed into explicit knowledge. There is therefore no ‘non-destructive’ test of tacit knowledge. An assessment of its proportion of total knowledge is only possible through practice itself, namely when knowledge is transferred and it is found that it does not meet the requirements.

[13] E.g., https://www.starmind.com/blog/capture-manufacturing-tribal-knowledge-starmind, June 19, 2025, or Schiedermair et al. (2026)

practitioners not primarily through formal instruction but through engagement in common practices. *Externalization* refers to the articulation of implicit knowledge in communicable form. Through interviews, narratives, metaphors, analogies, and documentation, aspects of practical experience are translated into explicit representations. *Combination* subsequently integrates newly externalized knowledge with existing bodies of explicit knowledge, allowing it to be systematized and disseminated throughout the organization. Finally, *internalization* transforms explicit knowledge back into implicit knowledge through repeated use and practical application, whereby documented procedures become embodied competences. Empirical studies repeatedly show that many aspects of practical expertise resist codification altogether (Gourlay, 2006). The model therefore highlights both the importance and the limits of knowledge transfer initiatives.

For the present discussion, two aspects of the SECI model are particularly relevant. First, *externalization* addresses the question of whether implicit practices can be transformed into explicit descriptions that can subsequently be used by genAI systems. Second, *socialization* questions whether implicit knowledge can be transferred directly from humans to genAI systems. While proponents expect genAI to either automate documentation or independently acquire implicit expertise as agentic systems, these expectations fail to explain how practical competence arises. To address this, we must focus on situated action, environmental feedback, and the continuous interaction between implicit practices and explicit representations.

## 4 Saying and Doing

Robert Brandom’s analytic pragmatism offers a way to specify what Nonaka and Takeuchi’s SECI model (1995) describes as externalization: the transition from implicit, practice-based abilities to explicit, linguistically articulated knowledge (Brandom, 1994). For Brandom, explicit knowledge derives its meaning from the practical contexts in which it is embedded. This distinction helps address an ambiguity in Nonaka’s — and earlier Polanyi’s — use of implicit knowledge. Implicit knowledge is sometimes treated as something that can, with sufficient effort, be made explicit, and sometimes as something that resists articulation in principle. Brandom’s framework reframes this issue by giving priority to practice rather than knowledge. Practices take place in the spatio-temporal world, whereas explicit knowledge belongs to the linguistic world of articulation, justification, and meaning. Knowledge develops only through the ongoing transformation between these domains. In what follows, the terms *practice* and *knowledge* are used accordingly, while the term *implicit knowledge* is used in a restricted sense: it denotes the practical ability required to perform a practice. Such ability becomes explicit knowledge only insofar as it can be linguistically articulated.

This does not imply that all practice can be fully translated into language; rather, it marks precisely the limit at which externalization reaches its boundary. In the following sections of this chapter, we outline the conditions without which it is not possible to make explicit or share the implicit knowledge embedded in practices.

## 4.1 Practice and Knowledge

For Brandom, practices and knowledge are closely intertwined. Both actions in the world (*doing*) and linguistic utterances (*saying*) are practices (Brandom, 2008). Saying differs from other practices because it introduces a semantic dimension: it uses vocabulary to make aspects of implicit practice explicit. Yet this does not mean that explicit knowledge can be detached from practice. Linguistic meaning depends on the practical contexts, inferential relations, and possible forms of action in which utterances are embedded (Table 1).

| | Practices | Example | Feedback loop | Directedness |
|---|---|---|---|---|
| **Doing** | implicit practice D | [organizing a workshop] | of perception & performance | at objects, events, or states in the world |
| **Saying** | implicit practice S +<br>explicit knowledge | [producing tokens] +<br>„The papers will be reviewed.” | of perception & performance +<br>semantic update-cycle | at produced tokens +<br>semantic content |

**Table 1:** *Saying* is a practice with an additional semantic component. The significance of the *saying* lies in the fact that it is followed by further instances of *saying* and, possibly, of *doing*. The utterance “The papers will be reviewed” gains thick meaning when it is connected to the practical activity of reviewing the papers, otherwise it has thin meaning as part of a linguistic sequence.

Brandom does not claim that *saying* without *doing* is meaningless. Speech and writing can generate meaning through inferential relations between utterances. This is the level at which LLM-based text completion operates: it produces plausible transitions from one token or statement to the next. Such transitions may be coherent and useful, but they remain forms of *thin saying* as long as they are not coupled to practices of *doing*. By contrast, an utterance with *thick* meaning connects the practice of *saying* with a practice of *doing* via a system of feedback loops.

This distinction is crucial for understanding LLMs. They can produce sayings, images, or videos insofar as these are generated through token-based operations. Moreover, they may trigger effects in the world through their tokens or by making function calls as AI agents. However, this does not mean that they have mastered the practices to which those effects belong. After all, calling a function is not the same as engaging in a practice. What LLMs lack is not output, but world-related *doing*: the capacity to connect what is said to continuous practical engagement, feedback, and correction. For them, *saying* is the only form of *doing.*

Thus, equating linguistic performance with practical competence is misleading. An LLM can generate the sentence “The papers will be reviewed,” but it does not participate in the reviewing practice that gives this sentence thick meaning. Its saying becomes practically consequential only through human or technical systems that act on it. What is said gains richer content only when it is embedded in feedback loops linking language to action in the world.

According to Brandom, the transformation of the implicit knowledge embedded in practices into explicit knowledge is largely successful when the explicit knowledge is *thick;* that is, when it is expressed through *saying* with *doing*. In the following sections, we will formulate five conditions that must be met for *saying* with *doing*: the *control condition*, the *real-world condition*, the *intentionality condition*, the *inference condition*, and the *update condition*.

## 4.2 Controlling Practices by Feedback Loops: the *control condition*

When can we refer to something as a practice? Are there processes that are not practices? A practice can be said to be mastered only when it is guided by a feedback loop. Brandom draws here on the cybernetic TOTE model developed by Miller et al. (1960): Test–Operate–Test–Exit. In this sequence, an actor tests the current state, intervenes through an operation, tests again, and repeats this cycle until the intended state is reached. Practical mastery therefore depends on continuous feedback between perception and performance. Actions influence the situation, but they do not determine it; they must be adjusted in response to what the world returns.

This *control condition* distinguishes controlled practice from mere steering. Steering proceeds with an open-loop control rather than continuous feedback and can therefore initiate or direct a process without mastering it. This distinction is central for understanding both delegation and AI agents. A single feedback signal may confirm that an instruction has been received or that an operation has been executed, but it does not amount to control over the practice itself. Delegation and AI-based function calls can therefore produce outcomes without transferring practical mastery.

The point becomes clear in ordinary embodied practices. Tying a shoelace cannot be learned or controlled through a single confirmation signal. It requires ongoing tactile and visual feedback about the position, tension, and movement of the laces. Only very simple actions, such as pressing a button or producing a sound, may succeed with minimal feedback. Complex practices, by contrast, require repeated adjustment within a perception–action loop. Without such feedback, there is no mastery of the practice, only the initiation or steering of a process.

#### *4.2.1 Delegation*

Delegation does not meet the control requirement imposed on a practice. Here, we explain in more detail why not. A manager who delegates a task does not necessarily possess the ability to carry out the delegated task themself. If a manager assigns the organization of a workshop to a secretary, this assignment is a practice of *saying*. It remains thin because it lacks the corresponding *doing*. The secretary, by contrast, masters the practice by carrying out the required steps and repeatedly coordinating with participants, service providers, and institutional constraints.

The secretary masters basic practices by performing them in the first person. The manager does not acquire this ability merely by issuing the instruction. Hegel’s master–slave dialectic is instructive here: the servant, not the master, develops through work thereby moves closer to true self-consciousness and, ultimately, to absolute knowledge (Hegel, 1986). Work is engagement with the world — without it, there is no coming to know or understand the processes of the world.

This distinction matters for understanding genAI agents. A lack of a particular basic practice can be compensated for by delegating to an expert. This differs from lacking a whole range of basic practices. Current genAI systems do not merely lack some specialized abilities; they lack embodied access to most basic practices. They cannot ride a bicycle, tie shoelaces, or comfort someone through a bodily gesture. More fundamentally, they lack the sensors, actuators, bodily structure, and world-directed feedback required for such practices. Following Brandom, we can say that genAI currently masters no basic practice except *saying*. Accordingly, for genAI the linguistic world is primary. For this reason, its careless deployment in our practical lifeworld is potentially risky. Embodiment through robotics might eventually solve this problem, but this remains a long-term challenge.

Current genAI systems involve several feedback loops. The innermost loop consists of the predicted token produced by an LLM, which is fed back into the model’s input. This feedback can be explained through the TOTE model: the test corresponds to the input vector, and the operation corresponds to the output of the token. The exit point is reached when the LLM’s response has been completed. The generation of chains of words by LLMs is thus a practice in Brandom’s sense: a form of *saying*.

AI agents can also trigger external services and process the returned results. However, this does not amount to controlling the delegated practice. First, continuous feedback in the TOTE sense is missing. Second, the agent remains within *saying*: it initiates an operation but does not participate in the practical activity that gives the operation thick meaning. The semantic update cycle characteristic of human interlocutors — where what is said is revised through practical engagement with the world — is absent.

From this discussion, we conclude that we want to understand delegation, whether initiated by a human or an AI agent, as the initiation of an action that is only a weak form of *doing*.

#### *4.2.2 Learning and Training*

The difference between learning and training can be viewed in a similar way as the difference between doing something and delegating it. Learning requires feedback. Here, too, two poles can be distinguished. On one side is independent learning by doing, based on continuous feedback received during the performance of an activity — that is, during a practice in the sense of the TOTE model. On the other side is guided, (self-)supervised learning in which a teacher primarily transmits explicit, linguistic knowledge.

Dreyfus (1978) describes the difference between these poles by comparing a novice and an experienced expert. Novices perform a task based on linguistically transmitted rules; experts act on the basis of experience. Training a novice requires a second or third person who guides and supervises the learning process. At the same time, the novice learns independently through doing. If this independent learning is missing, human task performance appears stiff, fails due to insufficient ability, or remains prone to error, because learned instructions and explicit rules can never cover all contingencies.

LLMs are trained primarily on linguistic data. This training is self-directed, embedded in task performance, and not continuous. Instead, it occurs episodically — per release — through curated training data and independently of current context and doing. Research is underway on continuous, multimodal learning that would allow ongoing adaptation of a world model through practice, as well as on training algorithms that do not rely on backpropagation. Yet backpropagation, the fundamental training algorithm for transformer-based large language models, is not only time- and memory-intensive due to its backward propagation steps; it is also unsuitable for any form of learning by doing (Dohare et al., 2024). In addition, the problem of catastrophic forgetting remains unresolved, as newly learned content can dominate, overwrite or destabilize earlier learnings (Ven et al., 2024). Because genAI lacks learning by doing, it is currently unable to acquire practical competence through experience as well as to control processes in the relevant sense. This means that the trained genAI does not meet the above-mentioned *control condition*.

### 4.3 Internal or External Origin of Feedback: the *real-world condition*

It matters not only whether a feedback signal for controlling a practice is continuous, singular, or absent. It also matters whether the signal comes from within the system or from the world. If feedback for a genAI system comes from the internal technical system, it will function well within this simulated or automated world. Fig. 1 above illustrates the principle of VC&D with a feedback signal from the compiler. Syntax errors and other errors identified by the runtime environment can thereby be corrected effectively.

This does not mean, however, that customers or service personnel will be satisfied with the system. Its application in the surrounding world — the spatio-temporal lifeworld of humans — may produce unpleasant surprises. If feedback for genAI comes from the surrounding world, then it can gain experience in that world and gradually adapt and improve. The origin of the feedback signal indicates the domain in which the system functions.

Therefore, the *control condition* is not sufficient on its own as a prerequisite for practice. It is equally important that the feedback signal originates from the real-world, where humans live, and not solely from the technical system. We call this requirement the *real-world condition*.

### 4.4 Directedness Toward Objects or Meanings: the *intentionality condition*

Another requirement we impose on practices is that they are directed or intentional. We refer to this as the *intentionality condition*. Practice is necessarily directed towards an object. Without an object, it is not practice. Brandom gives the example of an animal hunting prey, where the prey is the object of the practice of hunting. Human practices such as going for a walk may not appear to be directed toward a spatio-temporal object. In such cases, however, they are directed toward an immaterial goal, a state, or an event.

Speaking as a practice is directed toward the production of the next words. But this is not all. Brandom distinguishes practical intentionality, directed toward objects, from discursive intentionality, which becomes relevant when interlocutors speak about something. In that case, intentionality is directed not toward an object but toward the meaning of what is said; that is, toward semantic content. A linguistic utterance therefore has two distinct intentionalities: a practical intentionality directed toward objects and a discursive intentionality directed toward meanings.

LLMs say something by producing chains of tokens insofar as human interlocutors attribute semantically directed intentionality to them. This is unproblematic as long as only a thin semantics is assumed, distinct from the thick semantics of a human interlocutor whose language constantly accompanies their practices in the lifeworld.

### 4.5 Inferential Structure: the *inference condition*

So far, we have defined the conditions that must be met for an action to be considered a *doing*. Now we turn to *saying*. According to Brandom, TOTE cycles also form the basis of *saying*. S*aying*, however, requires an inferential structure. Pure linguistic utterances without inferential structure are conceivable; they may, for example, be produced by a parrot. But coherent utterances cannot be expected in such a case.

Inference means that one statement depends on other statements, and such dependencies can be described through if–then relations. *Inferential structure* means that every statement has premises and consequences. These cannot be derived solely from one’s own observation or experience; otherwise, a statement would remain merely subjective opinion. Statements, along with any required justifications, must be coordinated with other interlocutors to acquire objective validity. For this reason, normativity is another condition for inferential structure. Only when a statement is normatively embedded in a system of premises and consequences, or of claims and justifications, can meaning or semantic content be attributed to it. We call this the *inference condition*.

### 4.6 Semantic Update Cycle: the *update condition*

The inference condition requires correct inferences. Successive *sayings* are not necessarily coherent. In a changing world, we continually encounter observations or descriptions of them that do not match our experiences. Put in Brandom’s words, the world produces perceptual reports that may conflict with expected, inferred statements, thereby forcing the system to test and revise its commitments. Incompatibilities do not arise directly between language and world, but between perceptual reports and the consequences a system is committed to. Because these commitments are normative, they create pressure for correction.

Reference — and thus, also grounding — is not a mapping between words and objects. Rather, it emerges through the friction an adaptive system encounters in its engagement with the world. Grounding is therefore stabilized through feedback, incompatibility, and practical adjustment. When *doing* is used stand-alone, the inferential structure is missing — this is provided by *saying*. In the TOTE structure of doing, the operate phase follows immediately from the test phase. Saying, however, establishes coherence by inserting intentional states or processes with propositional content between the transition from perception (Test) to performance (Operate). This mediation by intentional states provides the necessary *inferential structure* for a *thick* discursive intentionality (see Fig. 2).

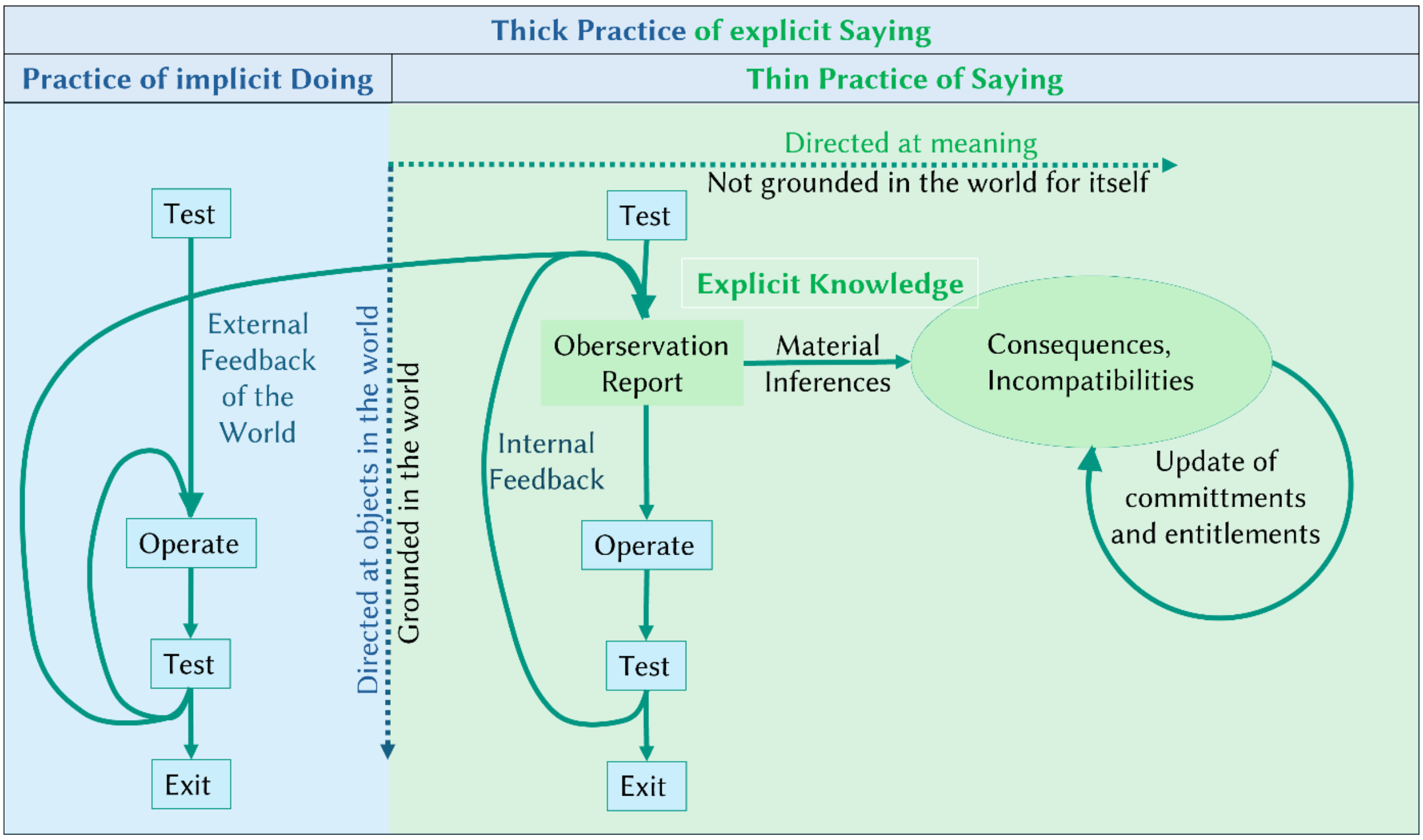

Fig. 2: An attempt to visualize thin and thick practices of saying and doing according to Brandom’s pragmatic philosophy. Figure by authors.

Brandom writes that the system updates its beliefs, preferences, and intentions and thereby moves from one functional state to another in the course of its engagement with its environment. Through this update process, inconsistencies between different consequences of a statement are also repaired when they are detected. A report of the perception of a state (Test) therefore triggers, on the basis of the system’s inferential structure, specific consequences that differ from those of the previous state. These consequences form part of the current intentional-inferential state.

Thick feedback structures are therefore structures in which intentional states are fully integrated into a perception- and action-bound feedback cycle. Thin discursive practices do not perform this integration. They are not organized as continuous TOTE cycles and are therefore not coupled to continuous perceptions and goal-directed actions. Practices are thin when they can be specified independently of objects, events, or states in the world. Like thin practices, thick practices consist of both an implicit and an explicit component. In thick practices, however, the implicit component is enriched by first-person experience in dealing with the world. This mixture is constitutive of thick practices, because without the implicit component, the capacity for adaptation and development would be lost. Thin practices are inferential because of their relations to other practices; that is, they have meaning through their inferential embedding. But this meaning is not as thick as the meaning of thick practices. Thin practices lack not only doing with feedback from the world; because they also lack friction with the world, they lack updating and thus learning by doing. Hence, they do not meet what we call the *update condition*.

## 5 Vibe Coding and Debugging as Thick or Thin Practices

VC&D with LLMs occupies an ambiguous position between thin and thick practices. Coding itself corresponds to *saying* under the specific norms of a programming language. In VC&D, natural-language descriptions are translated into programming-language instructions. Unlike natural language, programming languages possess a formally defined semantics. Instructions trigger operations and return results. In this sense, coding combines linguistic expression with the execution of actions in a technical system.

This becomes particularly apparent during debugging. A prompt can instruct a genAI coding agent to compile, execute, or test a program. The compiler, runtime environment, debugger, or testing framework then returns feedback in the form of syntax errors, runtime exceptions, failed test cases, or unexpected outputs. Based on this feedback, the genAI modifies the code and initiates another cycle[14]. The process is iterative and can be described using the TOTE model discussed earlier.

Since errors can be identified and corrected through repeated feedback loops, there might be good reasons to regard VC&D as a thick practice. This perspective can lead to increasingly functional solutions. Unlike ordinary text generation, the generated code is confronted with responses that directly relate to its performance. VC&D thus exhibits important characteristics of *saying*[15] including *doing*.

However, the feedback involved remains limited. Compilers, runtime environments, and test suites provide only discrete responses generated by technical subsystems rather than continuous feedback from the world. The genAI does not directly experience the consequences of its actions, nor does it participate in the broader context in which the software will eventually be used. The feedback loop therefore differs fundamentally from the feedback-rich practices through which human expertise develops.

[14] Such cycles are executed very quickly, which offers a significant time advantage over conventional programming.

[15] Unlike natural languages, a programming language is more formal, more standardized, has a simpler semantic structure, and requires a much smaller vocabulary. Despite these limitations, the lines of program code correspond to linguistic utterances — that is, to the *saying* introduced above.

This limitation is particularly visible in testing. While coding agents may be trained on code, tests, and their outcomes, selecting appropriate test cases is itself a crucial programming skill. Determining relevant scenarios, edge cases, and assumptions about future use requires practical judgment gained through experience with users, organizations, and technical systems. The genAI receives tests as part of its environment but does not learn how to design or choose them[16].

The distinction becomes even clearer in agile software development. Agile methods emerged from the recognition that requirements cannot be fully specified in advance. Successful development depends on continuous feedback from users, customers, organizations, hardware environments, and changing business needs. The relevant feedback loop therefore extends beyond the software system into a broader socio-technical world (see Fig. 3).

From this perspective, VC&D is thicker than ordinary language generation because it incorporates recurrent technical feedback. Yet it remains substantially thinner than human software development, which relies on interaction with a wider world and on tacit knowledge accumulated through experience. This helps explain both the strengths and limitations of AI-assisted programming: well-defined components can often be generated successfully, whereas complex enterprise systems require contextual knowledge that cannot be fully captured in code or test results alone.

Here, the lack of grounding in the world becomes apparent, which can lead to unexpected and potentially unaccountable outcomes. In an interview, Boris Cherny, the developer of Claude Code, stated that the problem of coding has essentially been solved for relatively simple codebases such as desktop and mobile applications[17]. For many enterprise customers however, the problem remains far from solved.

[16] This knowledge is typically not available to users of AI agents either, as providers tend to be highly opaque about the composition of training data and, in particular, about fine-tuning procedures.

[17] https://www.platformer.news/boris-cherny-interview-ai-jobs/, May 26, 2026

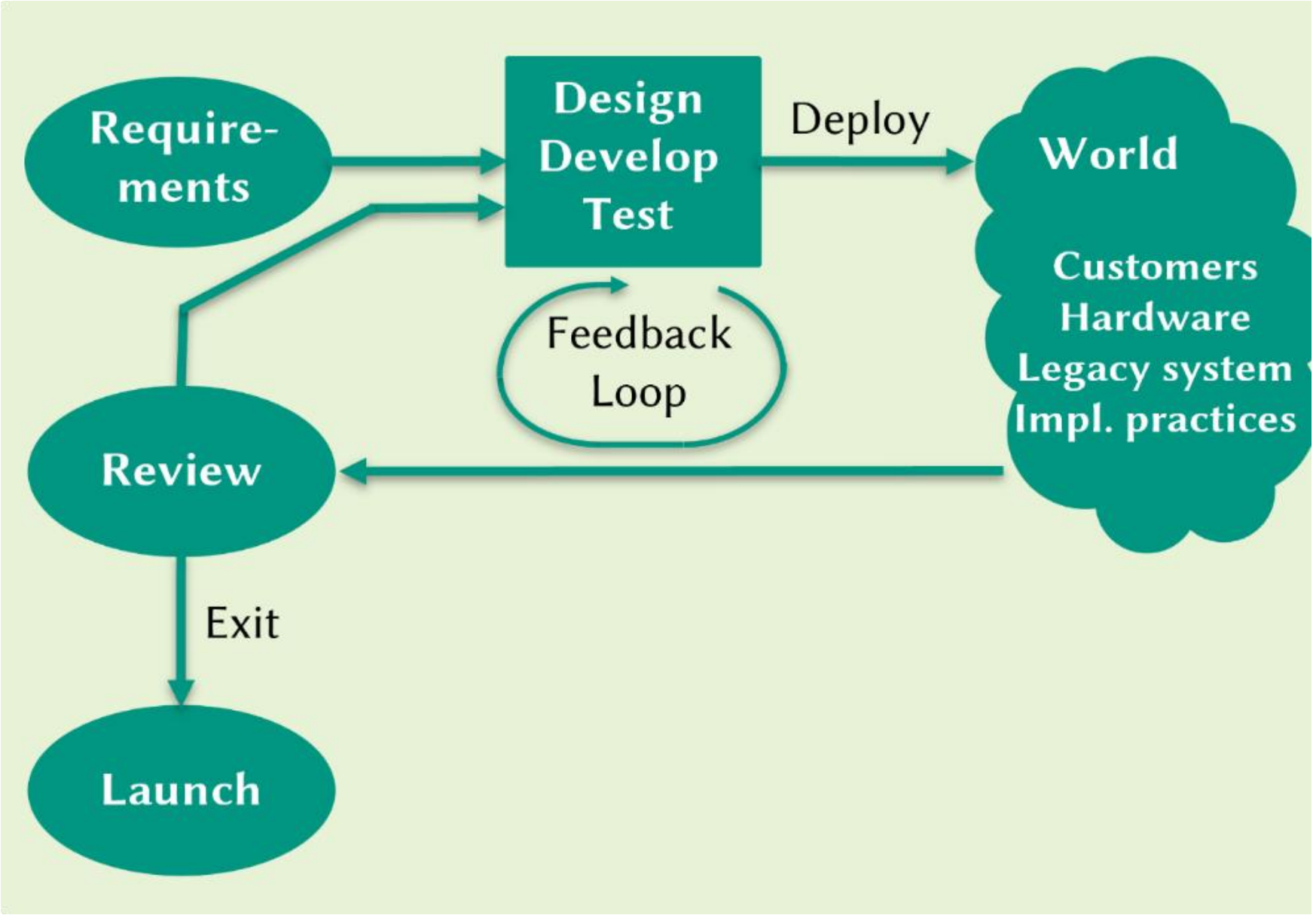

Fig. 3: Agile Software Development. Figure by authors.

A successful synchronization of implicit and explicit knowledge would imply that the knowledge of one actor can be effectively transferred to another. Yet the knowledge possessed by programmers is too diverse, contextual, and multifaceted for such synchronization to be achieved at present. As a result, its transfer to artificial agents cannot occur without qualitative losses[18].

# 6 Conclusion

This contribution has examined claims that genAI may replace skilled workers, using programmers and debugging practices as a paradigmatic case. Drawing on Brandom’s distinctions *implicit*/*explicit*, *thick*/*thin* and *saying*/*doing*, as well as Nonaka’s SECI model of knowledge creation and transfer, our analysis suggests that such claims rest on a narrow understanding of knowledge as information that can be represented and transferred. While genAI can perform specific tasks and generate outputs resembling expert performance, the equivalent replacement of skilled workers remains difficult, because expertise is deeply rooted in implicit, situated, and practice-based forms of knowing that cannot be fully externalized or synchronized with AI systems[19].

[18] https://www.normaltech.ai/p/why-ai-hasnt-replaced-software-engineers, June 11, 2026

[19] Of course, it is interesting to consider how the labor market will evolve in specific fields, given the possibility of widespread layoffs. Empirical evidence is still lacking for this prediction, just as it is for the question of how the quality of the results produced by LLMs depends on the level of implicit knowledge required to perform the tasks. We cannot provide such evidence in this conceptual paper.

Our analysis identified five conditions under which knowledge could, in principle, be transferred from human actors to artificial agents. Following Nonaka, this would require the successful transformation of implicit and explicit knowledge through processes of socialization, externalization, combination, and internalization. Current genAI systems participate only partially in these processes. Brandom’s distinction between *saying* and *doing* points to a more fundamental limitation: explicit representations derive their meaning from practical competencies and normative contexts. GenAI systems may reproduce the *sayings* of a practice, but they do not participate in the *doings* that give these statements their significance. Consequently, claims that genAI can replace skilled labour rely on a conception of knowledge as information or representation *rather* than as a practical accomplishment enacted within socio-material contexts.

*Rather* than replacing workers, genAI is more *likely* to transform occupational profiles. In software development, coding may become less central, while activities such as contextual interpretation, validation, coordination, and judgment gain importance. Similar dynamics are *likely* to emerge across other knowledge-intensive professions. Where organizations nevertheless pursue substitution strategies, the result may be work intensification, as remaining employees are required to compensate for those aspects of work that genAI systems cannot reliably perform.

From an STS and TA perspective, the key issue is not whether genAI can perform isolated tasks but how its integration redistributes expertise, authority, responsibility, and accountability. Demographic change may increase pressure to adopt AI-driven solutions, yet replacing human labour with genAI is not a straightforward technical substitution. It can create organizational and health-related risks if workers must absorb tasks genAI performs poorly. Emerging evidence already points to increased stress and burnout risks among programmers working intensively with genAI systems[20].

The role of implicit practices has been underestimated in automation narratives and governance debates. Organizations that fail to support the sharing and coordination of implicit knowledge risk increasing frustration, exhaustion, and work intensification. GenAI should therefore be understood not as a substitute for human expertise but as a participant in socio-technical constellations involving people, organizations, technologies, and infrastructures. This perspective shifts attention toward emerging forms of human–AI collaboration and new divisions of labour. Accordingly, AI governance should address not only accuracy and performance but also organizational conditions, responsibility allocation, hidden labour, work intensification, and skill

[20] https://techcrunch.com/2026/02/09/the-first-signs-of-burnout-are-coming-from-the-people-who-embrace-ai-the-most/, February 9, 2026

erosion. The future of genAI in knowledge work is thus likely to be shaped less by replacement than by the ongoing negotiation of human–AI divisions of labour.